\ifdefined\pdfoutput
\pdfoutput=1
\fi
\documentclass[11pt,a4paper]{article}

\usepackage[a4paper,margin=25mm,footskip=11mm]{geometry}

\usepackage[T1]{fontenc}
\usepackage[british]{babel}
\usepackage{amsmath}
\usepackage{newpxtext,newpxmath}
\usepackage{microtype}
\usepackage{graphicx}
\usepackage{xcolor}
\definecolor{ink}{rgb}{0.08,0.32,0.76}
\usepackage[font=small,labelfont=bf,labelsep=period,width=0.92\textwidth]{caption}
\usepackage{titlesec}
\usepackage{needspace}
\titleformat{\section}{\normalfont\large\bfseries}{\thesection}{0.8em}{}
\titleformat{\subsection}{\normalfont\normalsize\itshape}{\normalfont\thesubsection}{0.8em}{}
\titleformat{\paragraph}[runin]{\normalfont\normalsize\itshape}{}{0pt}{}
\titlespacing*{\section}{0pt}{20pt plus 4pt minus 3pt}{9pt plus 2pt}
\titlespacing*{\subsection}{0pt}{14pt plus 3pt minus 2pt}{6pt plus 1pt}
\titlespacing*{\paragraph}{0pt}{8pt plus 2pt}{0.6em}

\usepackage[hang,flushmargin,bottom]{footmisc}
\makeatletter
\def\ps@plain{\let\@mkboth\@gobbletwo\let\@oddhead\@empty\let\@evenhead\@empty
  \def\@oddfoot{\normalfont\fontsize{9.5}{11.4}\selectfont\hfil\thepage\hfil}\let\@evenfoot\@oddfoot}
\makeatother
\usepackage[authoryear,round]{natbib}
\setcitestyle{citesep={;},aysep={},yysep={,},notesep={: }}
\usepackage[hyphens]{xurl}
\usepackage[pdfencoding=auto,colorlinks=true,allcolors=ink]{hyperref}
\usepackage{bookmark}

\hypersetup{
  pdftitle={Security and Integrity: The Boundary Dynamics of Research Governance},
  pdfauthor={Keisuke Okamura},
  pdfkeywords={research security, research integrity, open science, research governance, geopolitics of science, talent attraction}
}

\newif\ifinbibliography
\DeclareRobustCommand{\orgauthor}[2]{\ifinbibliography #1 (#2)\else #1\fi}

\newcommand{\doi}[1]{\url{https://doi.org/#1}}

\begin{document}

%%%%%%%%%%%%%%%%%%%%%% TITLE %%%%%%%%%%%%%%%%%%%%%%
\begingroup
\renewcommand{\thefootnote}{\fnsymbol{footnote}}
\setlength{\footnotesep}{8pt}
\begin{center}
\vspace*{0mm}
{\fontsize{13.5}{25}\selectfont \textbf{Security and Integrity: The Boundary Dynamics of Research Governance}\par}
\vspace{14mm}
{Keisuke Okamura\footnote{Email: \href{mailto:okamura@alumni.lse.ac.uk}{okamura@alumni.lse.ac.uk}~|~ORCID: \href{https://orcid.org/0000-0002-0988-6392}{0000-0002-0988-6392}}\footnote{This article was written in a personal capacity; see \hyperref[decl:interests]{Competing interests}.}\par}
\vspace{1.5mm}
{\itshape Independent Researcher, Tokyo, Japan\par}
\vspace{6mm}
{\small December 2026\par}
\end{center}
\endgroup
\setcounter{footnote}{0}

\vspace{5mm}
\begin{list}{}{\leftmargin=10mm\rightmargin=10mm\topsep=0pt\parsep=0pt}\item\relax
\small
\begin{center}\bfseries Abstract\end{center}
\vspace{1mm}
\noindent\ignorespaces
%%%%%%%%%%%%%%%%%%%%%%%%%%%%%%%%%%%%%%%
Research security and research integrity are often discussed together, sometimes as near-synonyms or points on a single scale.
Yet conflating them obscures the real issue.
Academia judges integrity by universal norms it sets and upholds across borders.
Security judgements vary with the community those borders define.
These binary assessments on orthogonal axes define four quadrants.
One quadrant captures many cases policymakers cite: disclosure failures coincide with security concerns.
Another poses a harder, easily overlooked challenge: integrity is upheld, yet security concerns arise.
Individually legitimate choices can add up to `silent erosion'.
As researchers gravitate towards more attractive environments, one community gains an advantage over another with different security interests.
Where the latter struggles to develop and retain talent and technology, growing dependence on research systems elsewhere can erode its capacity to sustain, on its own terms, research it considers vital.
With AI-era open science and research platforms, this erosion can proceed at unprecedented speed and scale.
As technology advances and geopolitics shifts, who will retain the power to draw these boundaries tomorrow?
What sustains that power?
Higher walls and stricter compliance are not enough.
A community sustains that power when researchers worldwide keep choosing to participate in its scientific life and the next generation flourishes.
That requires research environments rooted in academic autonomy and utmost integrity, and interoperable infrastructure governed jointly across borders.
The four-quadrant framework offers academia and policymakers a compass for discerning, on both sides of shifting boundaries, what each must uphold and what both should pursue together.
%%%%%%%%%%%%%%%%%%%%%%%%%%%%%%%%%%%%%%%

\vspace{8pt}
\end{list}
\vspace{4mm}

%%%%%%%%%%%%%%%%%%%%%%% TEXT %%%%%%%%%%%%%%%%%%%%%%

%%%%%%%%%%%%%%%%%%%%%%%%%%%%%%%%%%%%%%%%%%%%%%%%%%%
\section{Introduction}\label{sec:intro}

Whenever policy discussions today turn to international cooperation in science and technology, two terms almost invariably arise: `research security' and `research integrity'.
Their meanings and the relationship between them have been widely debated.
The OECD, for example, recommends that countries and institutions incorporate research security considerations into their frameworks for research integrity \citep[11]{OECD2022IntegritySecurity}.
The Council of the European Union, for its part, identifies `ethical or integrity violations' as one category of research security risk, including the use of knowledge or technology to undermine the Union's values and fundamental rights \citep[recital 18(1)(c)]{CouncilEU2024ResearchSecurity}.
Both bodies link the two concepts, though in different ways.

Indeed, how the two concepts relate remains a source of uncertainty and confusion, and there appears to be little consensus across disciplines or countries.
Evidence from survey experiments and interviews suggests that academics and those who make and implement science and technology policy sometimes differ in how they understand security concerns and how much weight they give them \citetext{\citealp[38]{James2025European}; \citealp{Furnas2026Geopolitics}}.
In recent years, geopolitical tensions have strained international research collaboration and affected both the quantity and the quality of the work it yields \citep{Aghion2026ScientificIsolation,Jia2024USChinaNIH,KitajimaOkamura2025USChina}.
Under these conditions, differences in outlook can make it all the harder for academics and policymakers to act effectively together.

Scholarship on research security has developed rapidly in recent years, and efforts are under way to establish it as a field of study in its own right \citep{WalkerMunroShih2026Handbook}.
A growing literature compares national policies and examines how they are put into practice \citep{Shih2026Scandinavian,James2025European}.
Scholars have also asked what lessons research ethics and integrity might offer for research security policy \citep{Mollaki2026ResearchSecurity}.
While some have voiced concern about the `securitisation' \citep{Buzan1998Security} of science in the name of research security \citep[102]{ShihWagner2024Securitizing}, others have argued that greater attention to research security need not entail the securitisation of science \citep{Rueffin2026GermanyUS}.
A related approach examines changes in research security policy through the interplay of scientific globalism and scientific nationalism, two institutional logics that coexist and at times compete \citep[515--517]{Sa2026CanadaLeap}.

Policymakers, too, have repeatedly asked where research integrity and research security overlap and where they diverge.
Disclosure, for instance, is thought to serve both by making research more transparent \citep[12]{OECD2022IntegritySecurity}, and much of the discussion to date has focused on this point.
It has also been noted, however, that many definitions fail to distinguish clearly between the two \citep[1]{JASON2023ResearchProgram}.
Few attempts have been made to draw that distinction and account for the relationship within a single framework.
As interest in research security grows, a shared understanding of how the two concepts relate becomes all the more important if academics and policymakers are to keep the debate focused and constructive.
What we need first, before we turn to implementation, is not elaborate legal interpretation or a skilful turn of phrase but a firmer and more fundamental conceptual foundation.

I share many of the concerns that animate this scholarship and these policy proposals, but I approach them from a somewhat different angle, beginning with a few simple but fundamental questions.
Do research security and research integrity differ merely in degree along a single scale?
Does one encompass the other \citep[cf.][35--36]{NASEM2025Capstone}?
How might the movement towards open science \citep{UNESCO2021OpenScience}, itself a major influence on science and technology policy today, affect each of them?
And as research platforms evolve rapidly in the age of artificial intelligence (AI), transforming the very practice of research, how might they alter the relationship between the two concepts?
I take a long view of these questions, drawing on the perspectives of both academia and policy.

The core of my approach is to treat research integrity and research security as two independent axes of assessment, with a different community drawing the dividing line on each.
By examining the four quadrants they form and looking closely at the subtleties and dynamics of the boundaries between them, we can distinguish problems that ought to be addressed by upholding research integrity from those that call for other measures.
What emerges in particular is a distinct policy challenge: a community may see a threat to its security even when no one has violated a research norm.
The history of science and technology, so closely bound up with geopolitics, brings this pattern into sharper focus.
One aim of this article is to discern something of the structure underlying that history.

Section~\ref{sec:framework} begins by asking what national borders mean for each concept, develops the four-quadrant framework and examines each cell in turn.
Section~\ref{sec:history} draws on this framework to offer a hypothesis about a pattern running through the history of science, technology and security.
Section~\ref{sec:openscience} considers why those who provide the infrastructure on which research integrity depends may themselves be a source of security concern for others, and how rapid advances in AI are changing this relationship.
In Section~\ref{sec:policy}, I bring these strands together and, drawing on the four quadrants, formulate a fundamental principle of research security.
I conclude in Section~\ref{sec:conclusion} by reflecting on the nature of science and technology policy itself and the significance of the four-quadrant framework in that broader context.

%%%%%%%%%%%%%%%%%%%%%%%%%%%%%%%%%%%%%%%%%%%%%%%%%%%
\section{Conceptual Framework: The Four Quadrants}\label{sec:framework}

%%------------------
\subsection{The Significance of National Borders}

Let me begin by stressing an obvious fact: the concept of research integrity has a long history.
Research integrity binds every member of the research community and is arguably the most fundamental of the norms that define academia \citep{NASEM2017Integrity,ALLEA2023Code}.
In the spirit of the familiar dictum `science has no country' [\textit{La science n'a pas de patrie}] \citep[31, my translation]{Gingras2002Internationalite}, I take research integrity to be a universal concept, independent of national borders \citep{Merton1973NormativeStructure}.
Whether in Boston, Berlin or Bei{}jing, researchers must not engage in misconduct such as fabrication, falsification or plagiarism.
They must be transparent about their funding and affiliations, and disclose and manage conflicts of interest and commitment.

Science depends on the wide sharing of knowledge and on researchers submitting their findings to one another's scrutiny.
Research integrity, as I understand it here, requires both that researchers observe these norms and that the conditions under which science can put them into practice be preserved.
The spirit of these norms has survived wars, ideological conflicts and successive shifts in the geopolitical order.
I believe it will continue to do so.

\begin{figure}[t]
\centering
\includegraphics{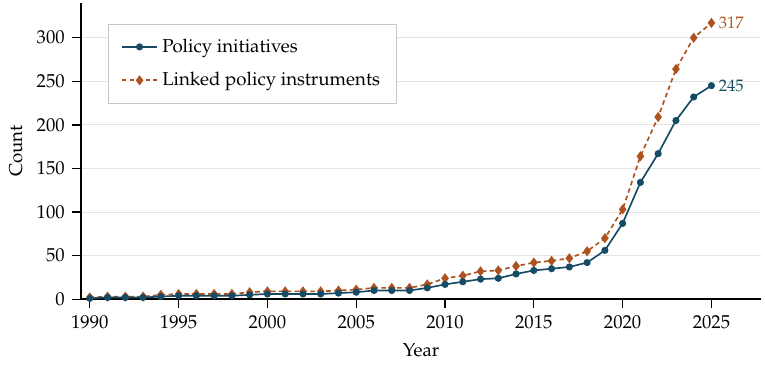}
\caption{\textbf{Research security policy initiatives active in each year, and their linked policy instruments, 1990--2025.}
Annual counts are reconstructed retrospectively from the recorded start and end years of initiatives.
Instruments are counted over the recorded duration of their parent initiative.
Initiatives with no start year are omitted; an initiative with no end year is treated as ongoing.
Source: Author's calculations based on STIP Compass \citep{ECOECD2026STIPCompass}.}
\label{fig:stip}
\end{figure}

By contrast, as far as I am aware, the term `research security' has been widely used in its present sense in policy circles for only a decade or so \citep{JASON2019FundamentalResearchSecurity,NSPM33,G7ResearchSecurityIntegrity,CouncilEU2024ResearchSecurity}.
Even a simple count of the measures in force each year shows a sharp rise since the late 2010s (Figure~\ref{fig:stip}).
The term gained prominence as geopolitical change brought new demands on policymakers at the intersection of science and security.
The main impetus came from concerns about national security amid strategic tensions between states with differing values and political systems.
Interwoven with these were concerns about economic security, particularly over technological advantage and dependence on external suppliers \citep{NSPM33}.\footnote{One approach to defining research security is to omit any reference to national or economic security so that the definition can apply across disciplines \citep[see, e.g.][17]{JASON2023ResearchProgram}.
This article builds on the very question that such an approach leaves open, namely whose security is at stake.}

The familiar dictum has a second, equally well-known clause: `If science has no country, the scientist must have one' [\textit{Si la science n'a pas de patrie, l'homme de science doit en avoir une}] \citep[31, my translation]{Gingras2002Internationalite}.
If we read the first clause as speaking of research integrity, the second goes to the very heart of research security.
In their relation to national borders, then, the two concepts stand in sharp contrast.
Research integrity has universal force across borders, whereas research security is bound by the frontiers of a particular country or, more generally, by the boundaries of a particular security community.
The two differ fundamentally in how they take shape, who judges them and how they are put into effect.
This is the central premise of my argument.

I use `country' here in the broad sense of a group of actors with shared security interests, so that the argument applies equally to a group of allies with common interests and values.
Depending on the context, I refer to such a group as a `security community' or, when the focus is on the setting in which research takes place, as a `research system'.

%+++++++++++++++++++++++++++++++++++++++++++++++++++++++++++++++++++++++++++
%+++++++++++++++++++++++++++++++++++++++++++++++++++++++++++++++++++++++++++

%%------------------
\subsection{The Limits of a One-Dimensional View}

One familiar account of the relationship between the two concepts goes something like this: `As geopolitical tensions intensify, conventional safeguards for research integrity no longer suffice to ensure security.
If we expand the checklist and strengthen those safeguards, we have a policy for research security.' This is a one-dimensional model.
On this view, the two concepts lie on a single scale defined by the stringency of the rules researchers must observe.
Research security lies further along that scale, as an `enhanced' or `advanced' version of research integrity.
Whatever the intention, policy language that incorporates security into integrity frameworks or routinely pairs the two can invite such a reading \citep{OECD2022IntegritySecurity,G7Bologna2024Communique}.

An account of this kind will often win a sympathetic hearing in a brief exchange with a politician concerned about security.
In most cases, however, it is unlikely to be of much help to those who must put policy into practice or manage research.
Where do the usual safeguards for integrity suffice, and where do special security measures become necessary?
Policymakers and academics alike can struggle to tell.
The result can be confusion in practice, with apparent agreement masking quite different understandings.
Above all, the two concepts are, as we have seen, poles apart in their relation to borders.
It is easy enough on paper to depict them as shading gradually into one another.
For researchers and those who administer research, however, what such a picture means in practice is inevitably unclear.

%%------------------
\subsection{An Inherently Two-Dimensional Relationship}

%+++++++++++++++++++++++++++++++++++++++++++++++++++++++++++++++++++++++++++
\begin{figure}[t]
\centering
\includegraphics[width=0.85\linewidth]{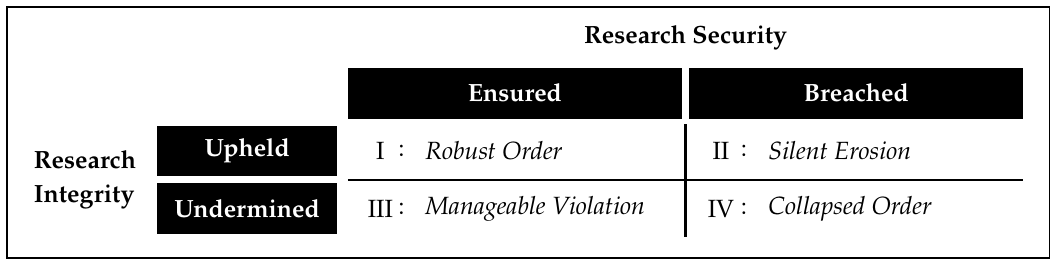}
\caption{\textbf{The four quadrants of research integrity and research security.}
The horizontal line separates cases in which integrity is upheld from those in which it is undermined, reflecting the norms and institutions of the research community.
The vertical line separates cases in which security is ensured from those in which it is breached, reflecting the judgement of a particular security community.
Each cell takes its name from its most characteristic case, although the label does not exhaust the range of cases it covers.}
\label{fig:quadrants}
\end{figure}
%+++++++++++++++++++++++++++++++++++++++++++++++++++++++++++++++++++++++++++

To see how concepts in different dimensions relate, we often plot them on orthogonal axes.
Consider a $2\times 2$ matrix (Figure~\ref{fig:quadrants}) based on two questions.
Is research security ensured or breached?
Is research integrity upheld or undermined?
Security is assessed from the standpoint of a community with shared interests \citep{Baldwin1997Security}.
In this framework, the vertical line is drawn by security policymakers or, more precisely, by a particular security community.
The horizontal line for research integrity, by contrast, is drawn by the collective judgement of the academic community.
That judgement takes shape through peer review and professional norms \citetext{\citealp{Polanyi1962Republic}; \citealp[3]{ALLEA2023Code}}.\footnote{The distinction lies in which community's standards apply, not in which organisation makes the assessment.
A university committee may review research on security grounds \citep[115]{NRC2004Biotechnology}, while a funding agency active in both policy and academia may help judge questions of integrity \citep[21, 69]{NASEM2017Integrity}.} The two axes thus have their origins in distinct spheres, each with its own values and principles of action.
The four quadrants they form bring into focus the tension between the nature of academic life and the exercise of political will.

Five points are worth bearing in mind.
First, the two axes are independent in the sense that a judgement on one cannot be inferred from a judgement on the other.
Second, to place a case in a quadrant, we must specify what we are assessing, whose standpoint we adopt and when we make the assessment.
Third, we may be assessing the conduct of an individual researcher, an institutional arrangement or an outcome for the research system as a whole.
In every case, the framework classifies situations, not countries or political systems as such.
Fourth, I use `breached' to include cases in which a security community identifies a security concern, even if no harm has yet occurred.
Fifth, identifying a concern does not in itself establish how well founded it is or how far any measures taken in response are justified.
With these distinctions in mind, let us consider the world each cell represents.

%%------------------
\subsection{Cell I: `Robust Order'}

Cell I, where research integrity is upheld and research security ensured, is the world that policymakers and researchers everywhere would surely wish for.
Little more need be said.
It is the ideal case in which the aims of those responsible for security and those of the academic community are realised together, whether through cooperation or by a stroke of good fortune.
Regrettably, from the standpoint of policymakers in many countries, the world today is not in Cell I. Even so, this cell remains our most important point of reference, for every proposal for governing research implicitly promises to bring us closer to it.

%%------------------
\subsection{Cell IV: `Collapsed Order'}

Cell IV, in which research integrity is undermined and research security breached, is a world that policymakers and researchers alike would wish to avoid.
On this, too, there can be little disagreement.
What strikes me as most important about this cell is how much of the often confused policy debate worldwide over `research security versus research integrity' in fact centres on it.

Consider an often-cited example.
Suppose a researcher working under a government contract or grant from country A also receives funding from country B or is affiliated with an institution there, but fails to disclose this relationship to A as required \citep{NSPM33,NSTC2022NSPM33Guidance}.
If country A sees a security concern in the omission, the case falls in Cell IV from its standpoint, whether or not the researcher deliberately withheld the information.
Yet this problem would never have arisen had the researcher met the ordinary requirements of research integrity, which include disclosure as a matter of course.
We need hardly invoke the concept of research security to make that point \citep[3--4]{JASON2019FundamentalResearchSecurity}.

Much the same can be said of other cases.
A country may have concerns about the improper transfer of scientific knowledge, technology or intellectual property to another country with which relations are strained, about the improper recruitment of its researchers, or about undue foreign influence on research \citep{OECD2022IntegritySecurity}.
Many cases of this kind, widely cited as examples of threats to research security, belong to Cell IV. One reason this cell attracts so much attention is that arrangements centred on disclosing funding and affiliations make it particularly easy to spot cases in which non-disclosure coincides with a security concern.

The relationship between research security and research integrity is often muddled.
Sometimes the two are treated as virtually synonymous.
At other times, they are placed on a single scale, as if they differed only in the seriousness of the consequences when either is compromised.
The character of Cell IV helps to explain this confusion.
The same event is illuminated by two beams of light meeting at right angles.
All that differs is the lens through which we see it as a problem.
There is no need to overcomplicate matters.
In the example of non-disclosure, one party's failure to uphold research integrity has given rise to a security concern for another.
Where integrity is reliably upheld, the particular security risk arising from non-disclosure is not merely reduced but removed at its source.

%%------------------
\subsection{The Asymmetry of Security}

What, then, of the two remaining cells off the diagonal, II and III? What worlds do they represent, and what follows for policy?

Before turning to them, let me draw attention to an asymmetry in the framework that arises from the vertical line drawn by a security community.
Looking at the very same situation, one country may see Cell I where another, with which it is at odds, sees Cell II. Whether a case falls in Cell I or II, or in Cell III or IV, depends entirely on the relationship between the security communities concerned and on whose standpoint we adopt.

Judgements about security, I must stress, are hardly ever absolute or universal.
They are local and relative, made by each country or group of allies in the light of its own circumstances.
We must always ask whose security is at stake, which values are to be protected and against what threats \citep[13--15]{Baldwin1997Security}.
Within the `borderless' academic community, by contrast, the underlying norms of research integrity are absolute and universal \citetext{\citealp{Merton1973NormativeStructure}; \citealp{Singapore2010Statement}}.
Or so, at least, it is believed.\footnote{Countries differ in how they define and investigate research misconduct \citep{Resnik2015Misconduct}.
Even definitions of research integrity may reflect national interests and cultural differences \citep[4]{JASON2023ResearchProgram}.
Whatever the variation in practice, I take the universality of the underlying norms as a premise of my definition of research integrity.} Who draws each line matters most in the two cells where the judgements diverge.
I turn first to Cell III and then to Cell II.

%%------------------
\subsection{Cell III: `Manageable Violation'}

In the world of Cell III, research integrity is undermined while research security is ensured.
What might such a case look like?

To see this, let us return to the hypothetical case of countries A and B that we considered under Cell IV. There, A saw the failure to disclose as a security concern.
But what if A and B were close friends and allies whose security interests fully coincided, or belonged to the same security community?
Or what if A simply did not regard B as a strategic rival?
Either way, if A sees no security concern, the case falls in Cell III. For A, which upholds the values of academic life, as indeed for B, the lapse in integrity is regrettable and calls for correction, a task that should fall primarily to the academic community itself.
A, however, sees no security problem in the situation itself.

In other words, from an academic standpoint, the failure to disclose is equally objectionable whatever the security relationship between A and B. But that very relationship may determine whether A places the case in Cell IV or Cell III. Cell III thus shows that a lapse in integrity does not automatically turn into a security problem.
It also prepares the ground for a more counterintuitive possibility, in which a security concern may arise even when integrity is fully upheld.

%%------------------
\subsection{Cell II: `Silent Erosion'}

We come at last to Cell II, the world in which research integrity is upheld and research security breached.
Some may wonder whether such a situation can really arise.
The answer is yes.
And it is this very cell, in my view, that poses the most difficult policy questions of all.
Yet it has received too little attention in policy debates on research security.

For a first clue, let us return to the researcher we met in Cell IV. Had the researcher told A about all ties with B from the outset, as required, the problem of non-disclosure would never have arisen.
Country A might still have concerns about the subject of the research, the choice of partner, the uses to which the results might be put or who receives training through the project \citep{Canada2024STRAC,NRC2004Biotechnology}.
Any such concern is no longer a matter of integrity.
It turns solely on the values and judgements that inform A's assessment of B from a security standpoint.
If the concern persists, the case falls in Cell II rather than Cell I.

But such concerns can at least be assessed case by case, for each project or partnership.
Reviews of research proposals and plans for publication, as well as conditions attached to funding, already address them, if imperfectly.
Responses range from assessing the risks of individual collaborations to setting eligibility criteria for funding in advance on the basis of the field of research and researchers' institutional ties, or even gauging the resilience of the research sector as a whole \citetext{\citealp{CouncilEU2024ResearchSecurity}; \citealp{Canada2024STRAC}; \citealp[526--527]{Sa2026CanadaLeap}}.

The real difficulty in Cell II lies beyond the individual case.
It concerns changes that unfold over long periods and across entire research systems, eluding any piecemeal response.
To see why, suppose that the leaders of country X regard country Y as a threat to their security, while researchers find in Y an ideal academic environment in which the highest standards of integrity prevail.
That a country can attract researchers even as other states see it as a strategic rival is hardly peculiar to any one time or place.
On the eve of the First World War, in which it would fight Britain and France, Germany was one of the world's leading centres of research, drawing young people from many countries to study science \citep{Ruegg2004Themes,Drewek2000Foreign}.
The United States, which later became a magnet for researchers from around the world, has also been seen by leaders elsewhere as a strategic competitor.

Driven by curiosity, researchers seek the best research environment their circumstances allow.
If Y can also offer ample resources and opportunities, researchers will naturally be drawn there.
As outstanding results attract attention, drawing still more leading researchers from around the world, a virtuous circle may take hold \citep{Merton1968MatthewEffect,Franzoni2012Mobility,Moser2014Emigres}.
What becomes of the resulting advances in science and technology lies largely beyond the control of the researchers who made them.
The ends those advances serve and the forms of power they confer depend in large measure on Y's political choices and on how it allocates its resources.
When country X sees a security concern in the very process by which researchers' legitimate choices concentrate power in Y, we are, from X's standpoint, in Cell II. The process can unfold entirely through legitimate academic activity, without espionage or misconduct.
It is `silent' precisely because there is no scandal, no violation of research norms.

Where do researchers work, with whom do they collaborate, and which infrastructure do they use?
Each choice may be entirely sound, yet taken together these choices may profoundly alter the pattern of dependence across a research system.
The sounder each choice is on its own merits, the easier it is for a review of individual decisions to miss the dependence they create collectively.
The problem is not a lack of integrity but the distance between the reasoning that guides academic choices and the reasoning that informs strategic judgements.

More generally, the principles that guide researchers and the strategic calculations of political leaders need not coincide \citep[9--10]{Wagner2008InvisibleCollege}.
Indeed, they are often at odds.
What looks ideal or entirely unproblematic to one may seem a long way from ideal to the other.
For many engaged in science as a borderless endeavour, the world does not fall into four quadrants.
Researchers may not readily see why policymakers draw the vertical line where they do, while policymakers may have only a limited sense of how the horizontal line is actually drawn and upheld within academia.
As a result, the two sides sometimes find it difficult to empathise with each other.
To understand Cell II and its neighbours, we must therefore see the same situation through the eyes of both researchers and those responsible for national policy.
I return to this dual perspective in Section~\ref{sec:policy}, where I derive a fundamental principle of research security.

%%%%%%%%%%%%%%%%%%%%%%%%%%%%%%%%%%%%%%%%%%%%%%%%%%%
\section{The Four Quadrants in Historical Perspective}\label{sec:history}

Has the world, then, suddenly become so complex that we now need these four quadrants to make sense of it?
Or have we faced the same question all along?
In what follows, I look back at a few episodes in the history of science and technology and attempt to reinterpret them through the lens of the four quadrants.

As I noted in the previous section, `research security' has only recently gained wide currency in policy circles.
Long before it did, however, we had repeatedly asked whom to compete with, what knowledge to protect and with whom to pursue research.
Consider the rivalry in nuclear physics between Britain and the United States on one side and Germany on the other during the Second World War, and the competition in aerospace engineering between the Soviet Union and the United States during the Cold War \citep{Gosling2010Manhattan,Logsdon2010Kennedy}.
Today the United States and China compete over semiconductors and AI. Time and again, the international community and academia alike have seen how scientific and technological capabilities can become central to national security and decisively alter the balance of power between states.

Looking back, we can see why security communities needed walls to protect knowledge that, if leaked, would have had immediate military consequences.
Yet even the highest walls could not keep all knowledge within them.
Through espionage, the Soviet Union obtained some of the most closely guarded secrets of the Manhattan Project, which developed the atomic bombs dropped on Hiroshima and Nagasaki \citep[93, 96--97]{Gosling2010Manhattan}.\footnote{Even at the time, some leading figures in academia and government were aware that building such walls might ultimately undermine security itself.
The physicist Niels Bohr urged the British and American leaders to pursue international cooperation on atomic energy \citep[100]{Gosling2010Manhattan}.
Vannevar Bush and James B. Conant, who led the US wartime research effort, likewise warned that continued secret development of nuclear weapons by Britain and the United States after the war could trigger an arms race with the Soviet Union \citep{BushConant1944}.} Under the pressures of war, science, long shared across borders, was turned into a means for the warring parties to harm one another.
Knowledge in an adversary's hands became a threat to one's own security.
Researchers may, of course, withhold their findings for a time in the course of legitimate competition.
What was taken from science here, however, was the freedom to decide for itself when and with whom to share its findings.
This forced suspension of one of its defining norms, the open sharing of knowledge \citep[273--274]{Merton1973NormativeStructure}, undermined the integrity of science.
This, too, is the world of Cell IV. In the case of non-disclosure discussed in Section~\ref{sec:framework}, a lapse in integrity gave rise to a security concern.
Here the causal sequence ran largely the other way---it was the demands of security that undermined integrity.

Who, then, was inside those walls?
Among the scientists at the heart of the Manhattan Project were outstanding researchers who had fled fascist persecution in Europe \citep{Rhodes1986AtomicBomb}.
The regimes that drove them into exile had undermined the very conditions under which science could put its own norms into practice \citetext{\citealp[272]{Merton1973NormativeStructure}; \citealp[3224]{Moser2014Emigres}}.
Yet in moving elsewhere, the scientists themselves had violated no norm of research.
And with them, knowledge too crossed the Atlantic.
What crossed borders was not only existing knowledge but also the capacity to create new knowledge.
When a shift in where that capacity resides becomes a security concern for a community, the dynamics of Cell II come into view.

Consider now the view from the United States during the Cold War.
When the Soviet Union launched Sputnik, the world's first artificial satellite, in 1957, the United States was shaken by the fear that it had fallen behind in science and technology.
What alarmed the United States was the very success of another country.
Here, too, was a glimpse of the world of Cell II. Chastened by the experience, the country responded by investing in the research environment itself, educating the next generation of scientists and engineers under the National Defense Education Act \citep{Clowse1981Brainpower}.
In 1982, in the midst of the Cold War, a committee of the US National Academy of Sciences reached a similar conclusion, finding that the nation would do better to pursue `security by accomplishment' than `security by secrecy' \citep[4]{NAS1982Corson}.

Efforts were also made across borders to build the very places that draw researchers to them.
In post-war Europe, twelve countries chose to share research facilities beyond the means of any one of them, establishing the European Organization for Nuclear Research (CERN) in 1954 \citep{Hermann1987CERN}.
The same idea later reached across the Cold War divide when Europe, Japan, the Soviet Union and the United States agreed to work together on the design of ITER, an international fusion project.
The project grew to include China, India and South Korea, and its framework came to unite even countries in strategic competition with one another around a single research facility \citep[283, 294--295]{McCray2010ITER}.
In these ventures we may glimpse both a vision of the world of Cell I and the resolve to pursue it through international cooperation.
Who is prepared to share such facilities with whom, however, can change over time.
In 2024, CERN ended its cooperation with Russia and Belarus upon the expiry of the respective international cooperation agreements \citep{CERN2023CouncilRUBY}.
It was the CERN Council, representing the member states, that drew the line.\footnote{The Council adopted these measures in the context of the war in Ukraine and made clear that they applied only to relations with institutions in the two countries and would not affect ties with Russian and Belarusian scientists affiliated elsewhere.
In the terms of the four quadrants, the vertical line was redrawn here on the basis of institutional affiliation, not the nationality of researchers.}

In other cases, by contrast, it was the horizontal line, drawn by the research community itself, that gained acceptance across borders.
In 1996, as work on sequencing the human genome was gathering pace, an international group of researchers, meeting with officials from their funding bodies, drew up the Bermuda Principles, which called for the rapid public release of sequence data.
One aim was to prevent the large sequencing centres from gaining a privileged position in the use and control of those data.
In adopting these principles, funders in several countries had to come to terms with, and at times even circumvent, national policies favouring patent protection or restrictions on data release \citep{MaxsonJones2018Bermuda}.
Those who set the rules can influence how research is conducted far beyond their own borders.

Even allies do not always view such influence in the same way.
In the 1980s, the rise of Japan's scientific and technological capabilities met with suspicion and wariness from some in Europe and North America, particularly in the United States.
Amid allegations that it was `free-riding' on basic research abroad, Japan proposed the Human Frontier Science Program (HFSP) to support international research in the life sciences \citep{Swinbanks1987HFSP}.
While its proponents in Japan saw the programme as a contribution to international cooperation, some observers in Europe and North America saw it as a means for Japan to gain access to basic research abroad \citetext{\citealp{HoC1989STCommittee}; \citealp[40]{NRC1997JapanST}}.
The episode illustrates the asymmetry of judgements about the same framework for international cooperation.
During the semiconductor trade dispute between Japan and the United States, meanwhile, the US Defense Science Board warned that, although the US defence sector still relied very little on foreign semiconductors, erosion of the domestic production base and of the country's technological lead could deepen that dependence \citep{DSB1987Semiconductor,Irwin1996Semiconductor}.
In the terms of this article, this concern belongs to the cumulative dynamics of Cell II. In both cases, the question was not whether anyone had violated the norms of research but where knowledge and capabilities were concentrated and who might come to depend on them.

Times have moved on.
In the changing landscape of international research collaboration, we can now discern the outlines of a `Shrinking-and-Polarising World' \citep[954--955]{Okamura2023ShrinkingWorld}.
While countries have generally drawn closer together \citep{Wagner2015Networks}, the United States and China, two major scientific powers, show signs of drifting apart amid geopolitical tensions.
These two countries are the principal contenders for technological supremacy in AI and in the high-performance and next-generation semiconductors on which it depends, while competition over practical applications of quantum technologies is gathering pace.
Beyond these lie technologies that call into question the very boundaries between living things and artefacts, cognition and the body, and the physical and digital worlds.
Many already appear on national or regional lists of technologies critical to security or are the subject of international efforts to establish norms \citep{NSTC2024CET,EC2023CriticalTech,UNESCO2025Neurotech}.
In each of these fields, the vertical and horizontal lines of the four quadrants will be drawn afresh.

From nuclear physics to space, to semiconductors, to AI and quantum technologies, and beyond.
Let us return to the question that opened this section.
The world did not suddenly become complex.
Long-standing questions have returned to the forefront of policy, now in the name of research security.
In every era, the question has been where outstanding researchers gather and whose rules and infrastructure the research community accepts.
Time and again, without anyone violating a norm of research, we have seen shifts in where researchers gather, who provides the infrastructure and sets the rules for research, and even who holds technological expertise and productive capacity.
Cell II comes into view when a community regards the consequences of these shifts as a security concern.
The very attempt to address that concern may, in turn, undermine the norms of science and open the way into Cell IV.

This underlying dynamic of talent and research infrastructure has endured, even as the stage on which it plays out has changed.
Research platforms now connect researchers around the clock and can have an immediate and far-reaching impact worldwide.
With AI woven deep into their workings, they are transforming that stage faster than ever, and in all likelihood irreversibly.
In the age of the Manhattan Project, the walls of secrecy could not entirely prevent even existing knowledge from escaping.
How, then, in this age of AI, could walls alone control where the people behind the next discovery will gather?

%%%%%%%%%%%%%%%%%%%%%%%%%%%%%%%%%%%%%%%%%%%%%%%%%%%
\section{Openness and Dependence in the Age of AI}\label{sec:openscience}

Let us listen again to the debate among policymakers about research security.
A familiar argument, in paraphrase, runs as follows: `Some areas of research should be open and others closed.
In the former, we should press ahead with open science.
In the latter, we must decide with care what information to share, with whom and on what terms.
The key to research security is to know where to draw the line between open and closed and how to strike the right balance' \citep[see, e.g.][]{G7ResearchCompact2021,CouncilEU2024ResearchSecurity}.
The Council of the European Union puts the principle succinctly in its recommendation, `as open as possible, as closed as necessary' \citep[recommendation 1(b)]{CouncilEU2024ResearchSecurity}.
The position is hardly new.
As early as 1985, during the Cold War, a US National Security Decision Directive (NSDD-189) stipulated that the results of fundamental research should remain unrestricted to the greatest extent possible and that classification was the means to use where national security required controls \citep{NSDD189}.

This line of reasoning, however, can carry an implicit assumption that research security problems arise only in areas that ought to be closed and never in those that remain open.
The same dichotomy also encourages us to see openness and security as a trade-off, with every gain in one coming at the expense of the other \citep{Biggs2026BinaryFramework}.
Attention naturally turns, then, to where to draw the line between open and closed.
But even if we could draw that line perfectly, would the areas left open be free of research security problems?

Knowledge may be open to all while the means of producing and testing it are concentrated in very few hands \citep{Aspesi2020OpenAccess,HAI2026AIIndex}.
The point I want to stress is that, as open science advances, some risks to research security may grow precisely because of that openness.
In the age of AI, open science not only accelerates the circulation of knowledge but can also concentrate research capacity itself in particular jurisdictions or research blocs, through a self-reinforcing cycle in which data, computing power, models and talent attract one another.
Platforms that appeal to researchers around the world may gain wide acceptance through the ordinary workings of academic life and, in time, become de facto standards \citep{DaSilvaNeto2023Platformization}.
Once academic practices and institutions have grown up around a platform, it is hard to leave \citep{Arthur1989LockIn}.
Thus, without recourse to secrecy or coercion, the power to shape what becomes widely known, what is valued and how research is conducted steadily accumulates.
It is within academia's own pursuit of the world of Cell I, and because of the openness of that pursuit, that the `silent erosion' of Cell II can proceed at unprecedented speed and scale.

It is worth recalling that arXiv, a pioneer of open science, was born in 1991 at Los Alamos National Laboratory, the nuclear weapons laboratory at the heart of the Manhattan Project \citep{Ginsparg2011arXiv}.
The practice of posting and sharing preprints spread to many fields, including the life sciences and medicine.
During the COVID-19 pandemic, preprints became a major channel of scholarly communication \citep{Fraser2021Preprints}.
From within the walls that had once stood highest came a way of circulating knowledge without walls.
Through it, the very norm of open sharing that wartime secrecy had once suspended there went on to transform the global research ecosystem.

The same dynamic extends beyond papers.
Platforms such as GitHub, where researchers share code, quietly shape where the products of research are kept and the formats and conventions in which they are passed on \citep{Escamilla2022GitHub}.
Yet even on a platform that has helped to open up knowledge, the vertical line of research security can be drawn.
In 2019, under US sanctions, GitHub suspended access to private repositories and certain other services for users in sanctioned regions \citep[940--941]{Zeitouni2021FLOSS}.
Whereas at CERN the member states collectively decided where to draw the line (Section~\ref{sec:history}), at GitHub the rules of a single jurisdiction determined where it fell.
As research activity concentrates on infrastructure within a single jurisdiction, the power to draw the line becomes concentrated there too.
A country may rank second in the world in research and still rely on infrastructure it cannot replace.
If someone else can unilaterally cut off access, the fate of that country's research is effectively in their hands \citep{FarrellNewman2019Weaponized}.
The dependence is already there, even while access remains open.

What, then, gives rise to this dependence? arXiv, GitHub and CERN have all played a major part in opening up knowledge.
The influence of those who build and run such infrastructure derives not from fencing anything off but from the willingness of researchers around the world to keep choosing it and entrusting their work to it.
For researchers, lack of access can mean missing the latest findings of others, losing ground in the race to establish priority and falling behind their peers.
The choice reflects not only intellectual affinity but also these very real stakes.
To have been chosen is itself a reason to be chosen again \citetext{\citealp[62]{Merton1968MatthewEffect}; \citealp{Arthur1989LockIn}}.

Indeed, similar dynamics run through academic life.
Journals ranked by impact factor, university league tables and prestigious academic prizes owe their enduring authority and appeal to the willingness of academics to recognise them and act accordingly.
Once that authority becomes bound up with national prestige, a measure devised elsewhere can become a target of national research policy \citep{Hazelkorn2009Rankings}.
The measures by which research is judged can thus come to shape what research is undertaken in the first place \citep[62, 73]{Hazelkorn2009Rankings}.
Even when everyone observes the norms of research, a community may then lose some of its ability to decide which questions matter and to pursue them on its own terms.

Let us return to the policy argument that opened this section.
Policymakers must decide what to release at the boundary between open and closed, and protect what must remain confidential.
Difficult as these decisions are, the task goes further.
Even if that line were drawn perfectly, the areas left open would not be free of research security problems.
Global patterns of dependence, and the security risks they bring, can emerge precisely because research information and environments embodying the values of open science are made as widely accessible as possible and attract researchers from around the world.
The pull of a research environment extends well beyond individual projects and collaborations.
It can shape research agendas, careers, the hierarchy of institutions, academic cultures and international trends.
Its effects can reach deep into industry, defence, military affairs and diplomacy.

In all this lies a link between research security, research integrity and open science as matters of policy, one that is easily overlooked in academia and policymaking alike.
The walls that research security sometimes requires and the openness that open science promotes are by no means opposite ends of a single spectrum.
Linked by the universal norms of research integrity, they interact through the dynamics of the two boundaries that divide the four quadrants and together drive the research ecosystem.

Rapid advances in AI are changing this picture in two ways.
First, they can deepen dependence by changing how research infrastructure affects security.
Researchers are entrusting more of their work to foundation models and AI agents at every stage, from framing questions and searching the literature to formulating hypotheses, running experiments, analysing and interpreting data, writing code, drafting papers and reviewing them.
As they do so, a community's very capacity to conduct research increasingly depends on which models it can use and whose jurisdiction governs the infrastructure through which it gains access.
Frontier models are difficult to replicate or replace, and their development and provision---and even the computing resources on which they rely---tend to be concentrated in a handful of firms and jurisdictions \citep{HAI2026AIIndex}.

Second, the horizontal line is shifting, changing what it means in practice to uphold research integrity.
Open science can make research more transparent, fairer and more accessible, and has helped to sustain the world above the horizontal line \citep{UNESCO2021OpenScience}.
Generative AI, however, raises afresh the question of where that line should run.
How far may researchers use AI, when must they disclose that use, and at what point does concealment amount to a violation?
Conduct that passed without objection yesterday may count as a violation today \citep{ALLEA2023Code}.
In principle, the horizontal line knows no borders.
As it shifts, the same act may fall in Cell I or Cell III depending on when and where it takes place.
But will it still be academia that draws that line?
Even if the academic community can still decide what researchers ought to disclose, what they can disclose may already have been decided by the providers of the models they use every day, through the design of those models and the terms governing their use.
If what can be disclosed comes to dictate what ought to be disclosed, the power to draw the horizontal line, too, will in effect have passed out of academia's hands.
For a community that sees a security concern in the very fact of depending on such models, what separates Cell II from Cell IV is whether science can still put its own norms into practice despite that dependence.

With the rapid advance of AI, discovery, verification and understanding may no longer proceed at the same pace.\footnote{A striking illustration of how verification can precede understanding comes from mathematics.
A proof of the Riemann hypothesis obtained in collaboration with AI was formally verified using an open-source proof assistant.
Yet it remained for mathematicians to uncover the ideas behind the proof \citep{Alpoge2026RH,LeanMathlib2026RH}.} Nor will the capacities they require necessarily reside in the same place.
To learn from discoveries made elsewhere, and to build new knowledge on them, is in the very nature of science.
But if we have no choice but to depend on infrastructure controlled by others both to verify those discoveries and to understand what they mean, can academics and policymakers still be said to draw their lines according to their own judgement?

%%%%%%%%%%%%%%%%%%%%%%%%%%%%%%%%%%%%%%%%%%%%%%%%%%%
\section{A Fundamental Principle of Research Security}\label{sec:policy}

What, ultimately, is research security meant to protect, and what is it meant to achieve?

As we saw in Section~\ref{sec:framework}, the academic community draws the horizontal line and the security community the vertical one.
While the historical episodes in Section~\ref{sec:history} illustrate how these lines have been redrawn over time as conditions in academia and in policy have changed, Section~\ref{sec:openscience} shows how the very power to draw them can pass into other hands as dependence on research infrastructure deepens.
Three questions follow.
Can those who ought to draw each line continue to do so?
How are the conditions that allow them to exercise that judgement changing?
How can academics and policymakers respond, separately and together?
In answering these questions, I derive a fundamental principle of research security.

As I see it, if we take researchers' conduct as our starting point, there are in fact just two situations in which we have a particular need for the term `research security'.
The first arises in Cell IV, when the academic community's own capacity for self-correction falls short.
The autonomy to uphold its own norms and correct its own failings is surely what makes academia what it is, and the source of its strength and dignity \citep{Polanyi1962Republic}.
If, even so, someone undermines integrity in a manner fundamentally incompatible with membership of the academic community, and behind that conduct lie particular security calculations or, more broadly, strategic interests outside academia, we have little choice but to treat it as a matter of security.
It is as simple, and as serious, as that.

The second situation is precisely that of Cell II. In the cumulative process at the heart of this article, what is at issue is not misconduct but success.
It is success elsewhere, achieved in full accordance with the norms of academic life.
A succession of sound decisions can shift elsewhere not only talent and research infrastructure but also intellectual leadership and even the power to set standards, with the result that a research system loses the capacity to carry out and sustain, on its own terms, the research it considers vital.
Measures designed for Cell IV have little purchase here.
Full disclosure can reveal where dependence lies, but cannot by itself undo it.
Existing measures are not wrong.
They are incomplete.

Building walls and guarding them can do little to address dependence that grows out of sound individual choices.
Taken too far, these measures can even backfire.
When policymakers impose excessive restrictions or needlessly press the research community to adopt them, they risk diminishing the value and appeal of their own research environment.
Far from resolving the wider problem of Cell II, they may drive researchers away and increase the very risks they sought to contain \citep{Xie2023Crossfire,Jia2024USChinaNIH,JASON2024Safeguarding}.
Moreover, the very walls erected in the interests of security can undermine the integrity of science.
As wartime secrecy showed, we may find ourselves in Cell IV even when there is not a single researcher whom the state ought to punish.
This is why ordinary scientific exchanges should not lightly be securitised in the name of research security.

The fact that needless intervention can backfire does not mean, however, that we may look away from the problems of Cells II and IV or put off dealing with them.
There are occasions when security measures are necessary \citep{CouncilEU2024ResearchSecurity,NSTC2022NSPM33Guidance,JASON2024Safeguarding}.
When they are, the policymakers who draw the line must set out the security case, justify the scope and duration of the measures, and make clear the price that science, and ultimately the state itself, will have to pay.
However difficult it may be to draw that line by trial and error, they must continue to account for their decisions in good faith.

Read in the light of history and of the scientific, technological and policy challenges of the age of AI, the four quadrants bring a further question into focus.
It matters which side of a line a case falls on today.
But who will still have the power to draw that line tomorrow?
In the long run, what research security must safeguard is nothing less than the power of those who ought to draw each line to keep drawing it according to their own judgement.
It makes a difference, of course, where talent and research resources are located.
Yet wherever they may be, the significance of that power lies in enabling those who aspire to the world of Cell I to continue shaping the course of science and of the wider world in keeping with that ideal.

And that power is sustained when researchers around the world accept the rules of a research system and choose, time and again, to take part in its scientific life, wherever they are based.
What draws them may be the institutions it has built or the opportunities it offers.
It may equally be admiration for a particular scholar, or an enduring attachment to the place and the relationships that once nurtured them.
Researchers nurture the next generation in the places they have chosen as their academic home.
It is through that endeavour that people learn to verify for themselves the discoveries made elsewhere, to understand what they mean, to inform policy decisions and, at times, to question them.
Such an environment, in turn, attracts new researchers.
This cycle is rooted in integrity and ample opportunities for research.
By sustaining it within their own research system, policymakers and the academic community each retain the power to draw the line for which they are responsible.
This, I submit, is the fundamental principle of research security.

In putting this principle into practice, we must not forget that a community's own success is, in the eyes of another, `success elsewhere'.
In seeking to preserve its own power to draw the line, one community may diminish another's power to do the same.
That is why it matters that those who share research infrastructure draw the line together, each bringing their own judgement to bear on who may use it, to what extent and on what terms.
The true test of joint governance is whether they can still redraw that line together when their interests diverge.
If they cannot, joint governance itself may open up new divisions.
If communities are to keep choosing to stay together, they must also be free to revisit the terms when necessary and, in some cases, to leave.
The harder it is to replicate or replace the infrastructure, as with the frontier AI models discussed in Section~\ref{sec:openscience}, the greater the need for deliberate efforts to preserve that freedom \citep[10--11]{KeohaneNye2012Power}.

When two communities, each free to leave, still choose one another and each contributes something essential to the other's research, `success elsewhere' can become each community's own success, too.
Here lies one way for both to move closer to the world of Cell I. Thus the power of those responsible for each line to keep drawing it according to their own judgement is sustained by academic autonomy, by research environments that scholars continue to choose, and by effective institutions for the joint governance of infrastructure.
When academics and policymakers work together to build open, interoperable research infrastructure and govern it jointly across borders, the very openness that can give rise to vulnerability can turn into a source of resilience \citetext{\citealp[paras.~17(i), 18(d)]{UNESCO2021OpenScience}; \citealp{POSI2025}}.

Here the channels of science and technology diplomacy also have a vital part to play.
When governments restrict cooperation between states on security grounds, which ties between researchers should remain intact?
That, too, is a judgement for those who draw the vertical line.
The history of the Cold War offers a revealing illustration of what such ties can mean.
Sustained exchanges between Soviet and American scientists on international security and arms control are credited with laying the groundwork for later talks between their countries' leaders \citep[2]{RoyalSocietyAAAS2010ScienceDiplomacy}.
Such channels are sustained in ordinary times, well before they are needed most, by people who move between the worlds of academia and policy and speak the language of both.

Robert R. Wilson, later the founding director of the Fermi National Accelerator Laboratory, had himself once worked behind those walls at Los Alamos.
In April 1969, appearing at a US congressional hearing, he was asked whether the accelerator then under construction had any bearing on the security of the country.
He replied that it had none.
Instead, he spoke of the respect we have for one another, of human dignity and of our love of culture.
What use, then, would the accelerator be in competition with the Soviet Union?
Pressed on this, he conceded that it might help in the long run, through the development of technology, but concluded that `this new knowledge has all to do with honor and country but it has nothing to do directly with defending our country except to help make it worth defending' \citep[13--14]{Wilson1969Testimony}.
Scientists each have a country of their own.
Yet the place where they come together to open up new horizons of knowledge is surely one where that pursuit is valued for its own sake.
In Wilson's testimony, and in the choice he went on to make,\footnote{The year after his testimony, Wilson personally approved a proposal for a joint experiment by American and Soviet physicists.
In 1972, it became the first experiment conducted at the accelerator \citep{Pronskikh2016E36}.} I discern that conviction and an aspiration towards the world of Cell I.

%%%%%%%%%%%%%%%%%%%%%%%%%%%%%%%%%%%%%%%%%%%%%%%%%%%
\section{Conclusion}\label{sec:conclusion}

I have sought to offer a broad view of the challenges facing research governance today, and of how they may unfold, by examining the relationship between research security and research integrity.
What I have put forward is a working hypothesis.
Its validity and scope will naturally vary with the field of research, the geopolitical circumstances and the wider historical setting.
Even so, I hope that, as a broad conceptual foundation, it will be of some use in the debates to come.

To illuminate the realities of research governance from different angles, and so to understand them in breadth and depth, is to lay a firm foundation for constructive international debate.
Such understanding is essential if the purely scientific value of autonomous academic endeavour, and the wider social value of which it forms part, are to flow back to society without interruption as the shared heritage of humanity, across disciplines and borders, across the sectors of academia, industry and government, and across generations.
Each era has something to teach us about how science and technology interact with policy.
We must keep revisiting those lessons as circumstances change and make an earnest and unremitting effort to reshape that relationship in the light of what we learn.
Seen against the four quadrants and the fundamental principle derived from them, it is also an effort by those who aspire to the world of Cell I not to relinquish the power to keep drawing their respective lines according to their own judgement.

Looking back, we find that, in every age, the form of the question itself has remained unchanged.
The boundaries that define the four quadrants---I (Robust Order), II (Silent Erosion), III (Manageable Violation) and IV (Collapsed Order)---shift over time, sometimes blurring and in places even merging, yet they remain.
What has changed is the stage on which the question is posed---the geometry and topology of the policy landscape around research security.
A solution found or adopted in one era may no longer be optimal in another.

That is why we must keep working, precisely where academic life and national policy meet and amid the tensions of that encounter, to find practicable solutions and rally people around them.
The progress and current state of science and technology, our accumulated experience of putting knowledge to work for human well-being, and changing international circumstances together supply the initial conditions, the boundary conditions and the variables that change over time.
We must solve the coupled equations governing the dynamics of an interacting many-body system, seeking in each age to minimise our distance from the world of Cell I. Any solution can be no more than approximate and, in the long sweep of history, no more than local.
And yet it is only through such sustained effort that, in an interconnected world, we can keep science and technology policy viable and remain answerable for the choices we make.
At some point we have to reconcile science and technology, which know no borders, with national policies that inevitably differ from country to country.
That takes a `leap of judgement'; we simply have to make the call.

Vannevar Bush laid the foundations of US science and technology policy after the Second World War.
His report, \textit{Science---The Endless Frontier}, seems to reflect just such a search by trial and error in his own day \citep{Bush1945}.
Bush was then a leading figure in American academia and had been at the centre of wartime policymaking on the Manhattan Project.
As I read it, the essence of his report to the President lies in the following three propositions \citep[6--7, 26--28]{Bush1945}.
Science must be free.
Science should serve the nation.
The relationship between science and the state must take institutional form.
More than eighty years ago, the United States made just such a call, binding the three together as a matter of national policy.
The solution was, I suspect, provisional by design.
And the country is still testing whether that choice was right \citep{Kratsios2026GoldenAge}.

Such is the nature of science and technology policy, if anything can properly be called by that name.
The tension between integrity and security explored in this article is a permanent feature of its very structure.
If science and technology policy could ever be wholly free of friction, it could no longer be framed state by state.
It could only take the form of a unified policy formulated at a truly global level.
And if we take the continued existence of states as a given, it is hard indeed to see how such a policy could ever come within our reach.

For that very reason, the four quadrants presented here will continue to serve as a compass by which to set our course amid shifting boundaries.
The four worlds they describe reveal the variety of problems that go by the name of research security.
Some can be left to academic self-regulation, while others call for policymakers and academics to act together.
Still others continue to unfold quietly, largely unrecognised.
In each case, those best placed to respond must choose the means best suited to the task and act before the opportunity passes.
None of this is easy.
There is, however, a world we can reach, or at least draw closer to, only through such sustained effort.
It is because academics and policymakers can envisage that world together and share that vision, and because we can believe that all who aspire to it will strive towards it together, that science and technology policy holds promise and, in each age, has a distinctive role to play.

%%%%%%%%%%%%%%%%%%% DECLARATIONS %%%%%%%%%%%%%%%%%%
\Needspace{11\baselineskip} % keep the declarations together, after the conclusion
\section*{Statements and Declarations}
\paragraph{Funding.}
This research received no specific grant from any funding agency in the public, commercial, or not-for-profit sectors.

\paragraph{Competing interests.}\phantomsection\label{decl:interests}
The author is employed by the Government of Japan and works on science and technology policy.
The views expressed in this article are the author's own and do not represent those of any organisation with which the author is or has been affiliated.
The author has no other relevant financial or non-financial interests to disclose.

\paragraph{Data availability.}
Figure~\ref{fig:stip} is based on publicly available records in the EC--OECD STIP Compass database (theme TH109, Research security).
The underlying data and code are available on Zenodo (\url{https://doi.org/10.5281/zenodo.25684541}).

\paragraph{Use of generative AI.}
The author developed the conceptual framework and argument, wrote the original manuscript and revised both the original and its English translation.
Generative AI tools were used to assist with translation, literature searches, reference checking and coding, and to provide feedback and suggestions on drafts.
The author reviewed the output and takes full responsibility for the content of the article.

%%%%%%%%%%%%%%%%%%%% REFERENCES %%%%%%%%%%%%%%%%%%%
\setlength{\bibsep}{2pt plus 1pt}
\setlength{\bibhang}{1.5em}
\renewcommand*{\bibfont}{\fontsize{9.5}{11.4}\selectfont}
\inbibliographytrue

\end{document}